\documentclass[conference]{IEEEtran}
\usepackage[T1]{fontenc}
\usepackage[utf8]{inputenc}
\usepackage{graphicx,amsmath,amssymb,booktabs,array,microtype,url}
\usepackage{cite}
\title{Toward Personalized Software Engineering: Discovering Operational Programming Styles through Latent Geometry}
\author{\IEEEauthorblockN{Giuliano Lorenzoni, Ivens da Silva Portugal, Paulo Alencar, Donald Cowan}
\IEEEauthorblockA{University of Waterloo, Waterloo, ON, Canada\\
\{glorenzo, iportugal, palencar, dcowan\}@uwaterloo.ca}}
\begin{document}
\maketitle
\begin{abstract}
Developer-adaptive AI systems require explicit representations of programming behavior rather than isolated coding conventions. Existing notions of programming style primarily capture formatting rules and superficial stylistic attributes, providing limited support for behavioral personalization. We introduce the \textit{Operational Programming Style Representation} (OPSR) framework, which constructs hierarchical behavioral representations from programming implementations through behavioral feature extraction, programming microstyle discovery, latent representation learning, operational style construction, and prototype-based representation. Using 3,200 accepted Python implementations from the APPS benchmark, OPSR discovers 53 recurring programming microstyles and organizes them into 14 operational programming styles through a continuous latent behavioral representation. The resulting representations exhibit interpretable structure, compositionality, prototype stability, and out-of-sample attribution within the learned representation. Our findings establish measurable properties of the learned operational representations, including compositional structure, prototype differentiation, and out-of-sample attribution consistency, supporting their investigation in future developer-adaptive systems.
\end{abstract}
\begin{IEEEkeywords}
Operational Programming Styles, Behavioral Representation Learning, Software Engineering, Latent Geometry, Personalized Code Generation
\end{IEEEkeywords}

\section{Introduction}

Artificial intelligence is transforming software engineering from task automation toward developer-adaptive assistance. Modern code generation systems, programming assistants, and software engineering agents increasingly seek to personalize their behavior according to individual developers, repositories, and development practices. Such personalization, however, requires explicit behavioral representations capable of describing \emph{how} developers construct software rather than simply \emph{what} software they produce.

Developers solving the same programming task often produce functionally equivalent implementations that differ substantially in decomposition strategies, abstraction mechanisms, control-flow organization, data structure selection, optimization decisions, and software engineering practices. These behavioral regularities extend beyond formatting conventions or coding standards, yet existing notions of programming style remain largely limited to formatting, naming conventions, and isolated stylistic attributes, providing only partial representations of programmer behavior.

This raises a fundamental question:

\begin{quote}
\emph{Can programming behavior be represented through latent operational structures suitable for personalized software engineering?}
\end{quote}

Answering this question requires representations capable of capturing high-dimensional implementation behavior, organizing it into interpretable latent structures, and demonstrating that the resulting abstractions correspond to meaningful programming behavior rather than clustering artifacts.

To address these challenges, we introduce the \textit{Operational Programming Style Representation} (OPSR) framework, which learns hierarchical behavioral representations directly from programming implementations.

We investigate whether programming behavior exhibits recurring behavioral regularities, admits stable latent organization, supports the construction of operational programming styles, produces interpretable and stable behavioral representations, and provides an effective representational substrate for personalized software engineering.

This paper makes three main contributions. First, we introduce OPSR, a hierarchical framework for constructing operational programming style representations from programming implementations. Second, we develop a representation learning methodology combining behavioral feature extraction, programming microstyle discovery, latent representation learning, probabilistic operational style construction, and prototype-based representation. Third, we demonstrate that the resulting operational programming styles exhibit interpretable structure, compositionality, prototype stability, and robust out-of-sample attribution, supporting their use as behavioral representations for future personalized software engineering systems.

\section{Related Work}

\subsection{Programming Style and Code Style Representation}

Programming style has long been recognized as an important dimension of software engineering practice, affecting readability, maintainability, collaboration, and developer comprehension. Early work established that source code varies along multiple dimensions beyond functionality, including formatting, naming, decomposition, commenting, and structural organization \cite{taxonomy,cstyle,codingstyle2}. More recent studies have investigated programming style representation, assessment, and automated feedback from empirical and educational perspectives \cite{autostyle1,autostyle2,ccheck,CSM,gradestyle}. These works demonstrate that coding style is measurable and behaviorally meaningful, but primarily focus on style assessment, feedback, or guideline compliance rather than style-controllable generation.

Related work on individual coding style representation further suggests that developer behavior can be embedded into latent representation spaces. Kovalenko et al. learn implicit developer representations through authorship-recognition models \cite{vector}, while recent studies on code stylometry and LLM-generated code attribution demonstrate that both human and generated programs exhibit detectable stylistic signatures \cite{authorship}. However, these approaches focus on attribution and analysis rather than controllable code generation.

\subsection{Style, Quality, and Personalized Code Generation}

Recent work argues that code generation should be evaluated beyond functional correctness. Studies on code quality, style inconsistency, readability, and multidimensional evaluation reveal that generated code may satisfy functional requirements while differing substantially from human implementations in readability, maintainability, robustness, or stylistic conventions \cite{quality1,codingstyle-inconsistencies,readability,quality2,metrics}. These findings motivate richer evaluation frameworks, but generally treat style as an observed property rather than an explicit controllability target.

The closest line of work investigates personalized and style-aware code generation. MPCoder and Style2Code propose personalized generation frameworks based on learned style representations, contrastive learning, and conditional decoding \cite{mpcoder,style2code}. Similarly, recent work on subjective coding preferences and preference alignment studies how LLMs respond to personalized coding requirements and optimization objectives \cite{codepreferences,codefavor,codeultrafeedback,codespa,dpo}. These approaches demonstrate growing interest in style-aware generation and preference alignment, but primarily evaluate whether personalization improves generation quality rather than whether discovered programming styles constitute reliable controllable variables.

\subsection{Personalization, Developer Adaptation, and Style Governance}

Personalization has become an increasingly important theme in LLM-based software engineering systems. Surveys on personalized language models formalize personalization as the adaptation of model behavior to individual users, contexts, and tasks \cite{personalization1}. In programming education, systems such as CoderAgent and related personalized programming frameworks emphasize modeling learner behavior, problem-solving strategies, and adaptive programming experiences \cite{coderagent,codingproblems,codingtasks}. Automated style feedback systems and style governance frameworks further investigate the relationship between individual coding preferences and repository-level consistency requirements \cite{autostyle1,autostyle2,definition1}.

Our work differs from these approaches by focusing on the
representation problem that precedes personalization and control.
Rather than evaluating a particular personalized generation system,
we investigate whether implementation behavior can be organized into
interpretable, compositional, and operationally stable
representations suitable for future retrieval, attribution, and style-conditioned generation.

\section{Operational Programming Style Representation Framework}
\label{sec:framework}

The \textit{Operational Programming Style Representation (OPSR)}
framework provides a behavioral representation layer for
characterizing how software is implemented rather than solely what
it computes. Its central premise is that effective personalization
requires explicit representations of programming behavior that
capture recurring implementation strategies across multiple levels
of abstraction.

Instead of defining programming style through formatting rules,
coding conventions, or isolated stylistic attributes, OPSR models
programming behavior as a hierarchy of behavioral representations.
Observable implementation evidence is progressively organized into
programming microstyles, latent behavioral representations,
operational programming styles, and representative behavioral
prototypes.

Importantly, OPSR does not assume that these representations
constitute a complete model of human programming behavior. Rather,
it provides an operational substrate through which programming
implementations can be represented, compared, organized,
interpreted, and subsequently evaluated for personalized software
engineering.

\begin{figure}[t]
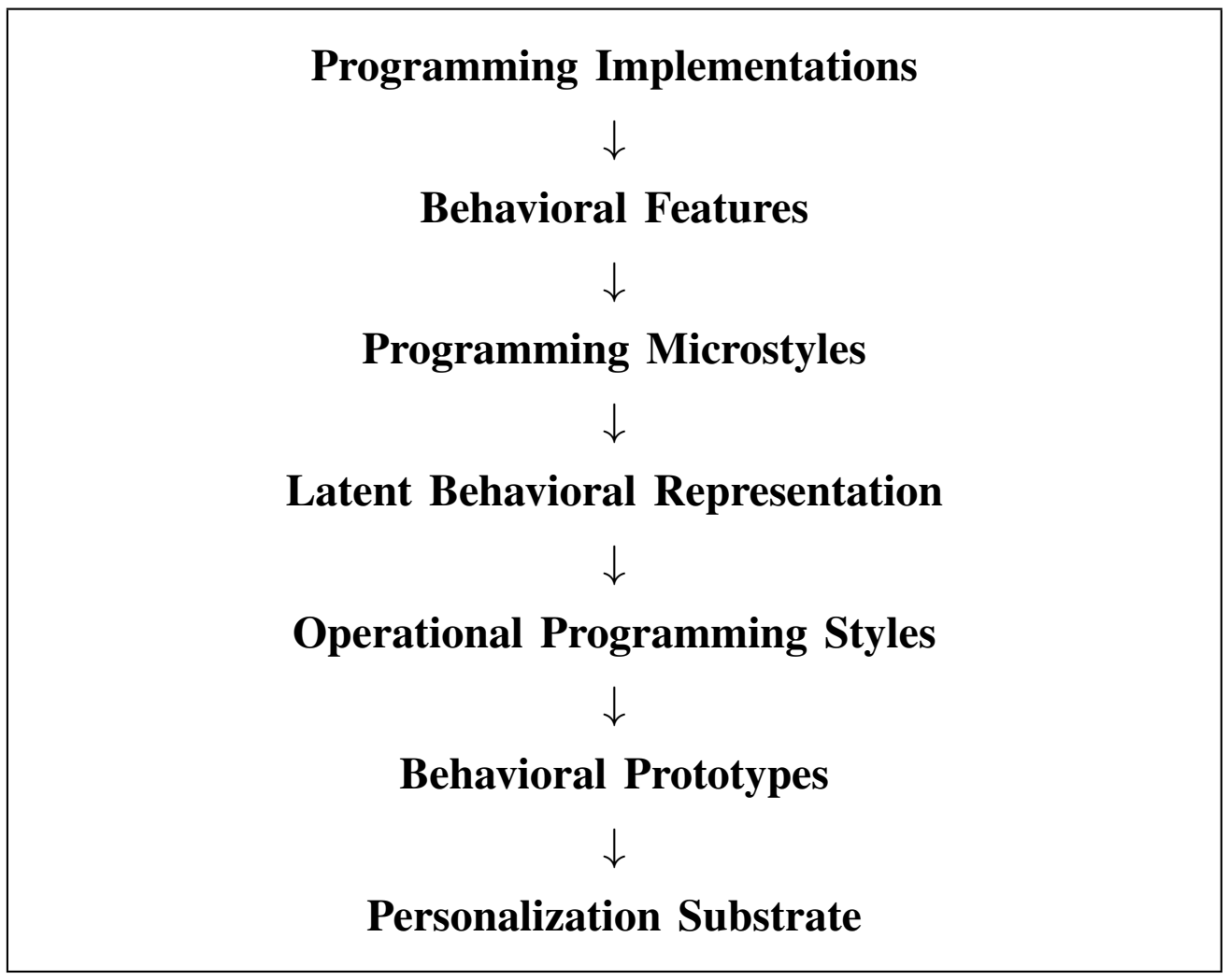

\centering
\small

\setlength{\fboxsep}{8pt}
\fbox{
\begin{minipage}{0.88\columnwidth}
\centering

\textbf{Programming Implementations}

\vspace{0.15cm}
$\downarrow$

\vspace{0.15cm}
\textbf{Behavioral Features}

\vspace{0.15cm}
$\downarrow$

\vspace{0.15cm}
\textbf{Programming Microstyles}

\vspace{0.15cm}
$\downarrow$

\vspace{0.15cm}
\textbf{Latent Behavioral Representation}

\vspace{0.15cm}
$\downarrow$

\vspace{0.15cm}
\textbf{Operational Programming Styles}

\vspace{0.15cm}
$\downarrow$

\vspace{0.15cm}
\textbf{Behavioral Prototypes}

\vspace{0.15cm}
$\downarrow$

\vspace{0.15cm}
\textbf{Personalization Substrate}

\end{minipage}
}

\caption{
Conceptual organization of the Operational Programming Style Representation (OPSR) framework. Programming implementations are progressively transformed into increasingly abstract behavioral representations, culminating in operational programming styles and representative behavioral prototypes that constitute a substrate for personalized software engineering.
}

\label{fig:opsr_framework}

\end{figure}

Figure~\ref{fig:opsr_framework} summarizes the conceptual
organization of the proposed framework.

\subsection{Behavioral Representation}
\label{sec:behavioral_representation}

The first component of OPSR represents programming
implementations through explicit behavioral
representations that capture how software is
implemented rather than what it computes.

Let

\[
P=\{p_1,p_2,\ldots,p_n\}
\]

be a collection of programming implementations. Each
implementation is mapped to a behavioral representation

\[
f:P\rightarrow\mathbb{R}^{d},
\]

where

\[
\mathbf{x}_i=f(p_i)\in\mathbb{R}^{d}
\]

is a $d$-dimensional behavioral descriptor associated
with implementation $p_i$.

Behavioral representations encode observable
implementation evidence—including decomposition,
control-flow organization, abstraction mechanisms,
data structure usage, algorithmic decisions, and
software engineering practices—allowing
functionally equivalent programs to occupy different
positions in the behavioral representation space.

These representations constitute the foundation of
the OPSR framework, supporting higher-level
behavioral abstractions including programming
microstyles, operational programming styles, and
behavioral prototypes.

\subsection{Hierarchical Operational Representation}
\label{subsec:hierarchical_representation}

OPSR organizes programming behavior as a hierarchy of
progressively richer abstractions. Observable implementation
features are combined into programming microstyles, which are
subsequently organized into higher-level operational structures
and representative behavioral prototypes.

Conceptually, the hierarchy is expressed as

\begin{equation}
\mathbf{x}_i
\rightarrow
\mathbf{m}_i
\rightarrow
\mathbf{h}_i
\rightarrow
s_i
\rightarrow
\mathbf{p}_{s_i},
\label{eq:hierarchical_representation}
\end{equation}

where $\mathbf{x}_i$ denotes the implementation-level behavioral
representation, $\mathbf{m}_i$ its microstyle representation,
$\mathbf{h}_i$ the intermediate hierarchical organization,
$s_i$ an operational programming style, and
$\mathbf{p}_{s_i}$ its behavioral prototype.

Microstyles capture recurring local combinations of behavioral
features, whereas operational styles summarize broader,
multivariate configurations of implementation behavior. The
hierarchy should therefore be interpreted as a representational
abstraction rather than a fixed taxonomy of programmers or source
code.

\noindent\textbf{Illustrative microstyle example.} The following schematic
Python implementations are functionally equivalent for a collection
\texttt{items}, but organize their control flow differently:
\begin{center}
\begin{minipage}{0.95\columnwidth}
\footnotesize
\begin{verbatim}
# A: Guard clause
def count_items(items):
    if not items:
        return 0
    return len(items)

# B: Explicit branching
def count_items(items):
    if items:
        return len(items)
    else:
        return 0
\end{verbatim}
\end{minipage}
\end{center}
Implementation A uses an early-return guard clause; B expresses the
same behavior through explicit branching. These observable choices
illustrate local microstyle indicators rather than distinct operational
styles, which are multivariate compositions. The examples are schematic
and are not drawn from the evaluation corpus.

\subsection{Latent Behavioral Representation}
\label{subsec:latent_representation}

Behavioral representations alone do not explicitly expose the
higher-order organization underlying programming behavior. OPSR
therefore models programming implementations within a continuous
latent behavioral representation, where geometrically nearby
implementations exhibit similar operational characteristics.

Formally, let

\[
\mathbf{z}_i
=
g(\mathbf{x}_i)
\in
\mathbb{R}^{k},
\]

where $g(\cdot)$ denotes a latent representation learning
transformation and $\mathbf{z}_i$ is the resulting latent
behavioral representation of implementation $p_i$.

The latent space provides a continuous behavioral organization in
which local neighborhoods correspond to recurring implementation
patterns. Rather than defining programming styles directly,
operational programming styles emerge as coherent behavioral
regions within this latent representation.

This latent organization constitutes the representational bridge
between observable implementation evidence and higher-level
operational programming styles. The specific representation
learning procedure used to construct the latent space is described
in Section~\ref{sec:experimental_design}.

\subsection{Prototype-Based Representation}
\label{subsec:prototype_representation}

Latent behavioral representations alone provide limited
interpretability. OPSR therefore associates each operational
programming style with representative behavioral prototypes that
ground abstract behavioral regions in observable programming
implementations.

Formally, let

\[
S=\{s_1,s_2,\ldots,s_m\}
\]

denote the set of operational programming styles. Each style
$s_j$ is associated with a prototype

\[
\mathbf{p}_j
=
h(s_j),
\]

where $h(\cdot)$ maps an operational style to its representative
behavioral prototype.

Prototype-based representations provide three complementary
functions within OPSR. First, they anchor latent behavioral
regions to concrete implementations, improving interpretability.
Second, they enable attribution of unseen implementations through
behavioral similarity. Third, they support comparison among
operational programming styles using representative behavioral
references rather than isolated implementations.

Prototype construction and out-of-sample attribution are
described in Section~\ref{sec:experimental_design}.

\subsection{Desired Representation Properties}
\label{subsec:representation_properties}

A behavioral representation intended to support personalized
software engineering should satisfy a set of desirable
representational properties. These properties establish the
criteria used throughout this paper to assess whether OPSR
constitutes a suitable substrate for developer-adaptive AI
systems.

Specifically, the proposed framework is evaluated with respect
to five complementary properties:

\begin{itemize}

\item \textbf{Interpretability}: behavioral representations should
admit meaningful semantic interpretation.

\item \textbf{Separability}: distinct operational programming
styles should correspond to distinguishable behavioral regions.

\item \textbf{Compositionality}: higher-level behavioral
representations should emerge from coherent combinations of
lower-level behavioral structures.

\item \textbf{Behavioral Consistency}: similar implementations
should exhibit similar behavioral representations.

\item \textbf{Prototype Stability}: representative behavioral
prototypes should remain stable under out-of-sample attribution.

\end{itemize}

These properties define the evaluation criteria investigated in
Section~\ref{sec:results}.

\section{Experimental Design}
\label{sec:experimental_design}

\subsection{Experimental Overview}
\label{subsec:experimental_overview}

This section describes how the Operational Programming Style Representation (OPSR) framework is instantiated to discover operational programming styles from programming implementations.

Starting from a corpus of functionally correct Python programs, the proposed methodology progressively transforms observable implementation evidence into increasingly expressive behavioral representations. The complete pipeline consists of six sequential stages: (1) corpus construction, (2) behavioral feature extraction, (3) behavioral representation learning, (4) operational style representation, (5) prototype construction and out-of-sample attribution, and (6) representation evaluation.

Rather than relying on predefined programming style taxonomies, OPSR discovers behavioral regularities directly from implementation evidence. Behavioral features are progressively organized into microstyles, latent behavioral representations, operational style regions, and representative behavioral prototypes, providing the representational substrate for personalized software engineering.

\begin{figure*}[t]
    \centering
    \includegraphics[
        width=0.93\textwidth,
        keepaspectratio]{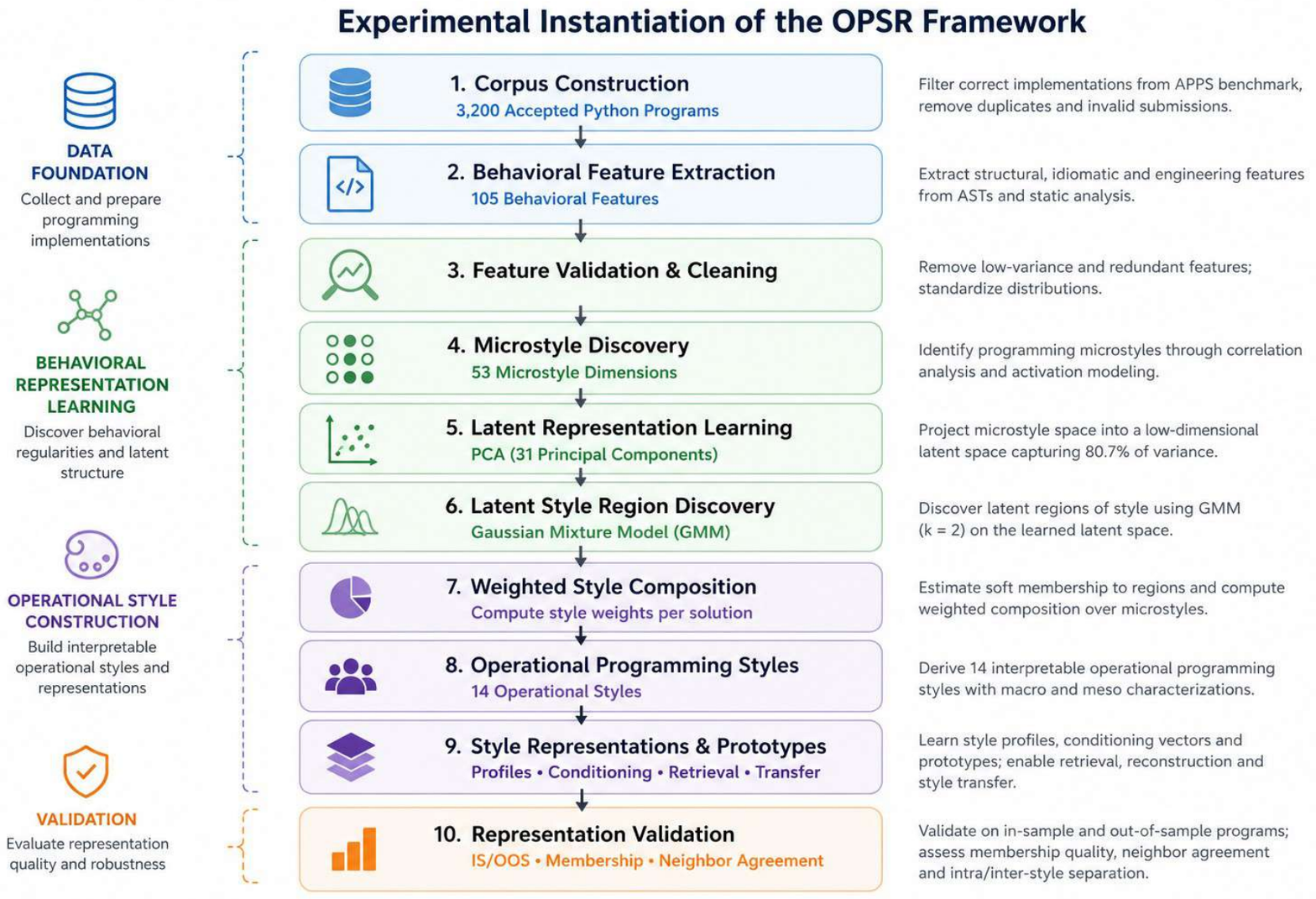}
    \caption{
    Experimental instantiation of the Operational Programming Style
    Representation (OPSR) framework. The pipeline transforms 3,200
    accepted Python implementations into 105 validated behavioral
    features, 53 programming microstyles, a latent representation
    constructed with PCA, operational style regions modeled with GMM,
    and 14 operational programming styles. The resulting representations
    support prototype construction, retrieval, transfer, out-of-sample
    attribution, and representation validation.
    }
    \label{fig:experimental_pipeline}
\end{figure*}

Figure~\ref{fig:experimental_pipeline} summarizes the complete experimental workflow.

\subsection{Programming Corpus}
\label{subsec:programming_corpus}

The experimental study uses accepted Python solutions collected from the APPS benchmark. To minimize variability unrelated to programming behavior, only functionally correct implementations were retained. Duplicate, incomplete, and invalid submissions were removed during preprocessing.

The final corpus contains 3,200 accepted Python implementations spanning a diverse collection of programming problems. Although programs solve different tasks, multiple developers frequently adopt distinct implementation strategies for the same problem, providing rich behavioral variability while controlling for functional correctness.

Throughout the remainder of the pipeline, these implementations constitute the observable evidence from which operational programming styles are progressively constructed.

\subsection{Behavioral Feature Extraction}
\label{subsec:behavioral_feature_extraction}

The first stage of the OPSR pipeline transforms raw programming implementations into structured behavioral observations. Rather than treating source code as plain text, each program is represented through a multidimensional behavioral feature vector describing how the solution was constructed.

Behavioral features are extracted through a static analysis pipeline that captures complementary aspects of programming behavior, including lexical, structural, idiomatic, and software engineering characteristics. Collectively, these descriptors characterize implementation decisions while remaining independent of the semantic content of the programming task.

Formally, given a corpus of programming implementations

\[
\mathcal{P}=\{p_1,p_2,\ldots,p_n\},
\]

each program is mapped to a behavioral feature vector

\[
\phi:\mathcal{P}\rightarrow\mathbb{R}^{105},
\]

producing the behavioral feature matrix

\[
\mathbf{X}
=
[\phi(p_1),\phi(p_2),\ldots,\phi(p_n)]^{T}.
\]

The resulting representation contains 105 behavioral features spanning four complementary categories: lexical characteristics, structural organization, programming idioms, and software engineering practices. Together, these features provide observable evidence of implementation behavior while remaining agnostic to program functionality.

Before representation learning, the extracted features undergo an automatic validation and cleaning stage. Continuous variables are standardized using z-score normalization, missing values and zero-variance descriptors are removed, and highly redundant features are identified through correlation analysis. This preprocessing step produces a consistent behavioral representation suitable for subsequent latent representation learning while preserving the behavioral variability present across implementations.

Table~\ref{tab:feature_groups} summarizes the four categories of behavioral features used throughout the remainder of the pipeline.
\begin{table}[t]
\centering
\caption{Behavioral feature categories.}
\label{tab:feature_groups}

\small
\begin{tabular}{lp{3.8cm}}
\toprule
Category & Examples \\
\midrule
Lexical &
Identifiers, literals, comments \\

Structural &
Functions, control flow, nesting \\

Idiomatic &
Comprehensions, generators, Python constructs \\

Engineering &
Validation, exceptions, documentation \\
\bottomrule
\end{tabular}

\end{table}

\subsection{Behavioral Representation Learning}
\label{subsec:representation_learning}

The validated behavioral feature matrix is progressively transformed into an operational representation of programming behavior. Rather than directly clustering implementations, OPSR constructs the representation through four successive stages: programming microstyle discovery, latent representation learning, operational style construction, and prototype-based behavioral representation.

Programming microstyles are first derived from recurring patterns of behavioral feature co-occurrence, producing a compact representation that captures implementation regularities beyond individual behavioral descriptors. Let

\[
\mathbf{M}\in\mathbb{R}^{n\times m}
\]

denote the resulting microstyle representation, where \(m=53\) corresponds to the discovered programming microstyles.

To reveal higher-level behavioral organization, the microstyle representation is projected into a continuous latent space using Principal Component Analysis (PCA),

\begin{equation}
\mathbf{Z}=\mathbf{MW},
\end{equation}

where \(\mathbf{W}\) denotes the retained principal components defining the latent behavioral representation. Behavioral regions are subsequently identified within this latent space through probabilistic region modeling, after which a weighted style composition procedure aggregates complementary behavioral regularities into operational programming styles.

The resulting operational representation is defined as

\begin{equation}
\mathcal{S}
=
\{S_1,S_2,\ldots,S_{14}\},
\end{equation}

where each operational programming style corresponds to a coherent combination of programming microstyles rather than a single behavioral cluster. For each operational style, representative behavioral prototypes, style profiles, and conditioning vectors are subsequently constructed to support retrieval, attribution, and downstream personalization tasks.

Finally, the resulting representation is evaluated according to the representational properties introduced in Section~\ref{subsec:representation_properties}, including interpretability, separability, consistency, compositionality, and prototype stability. The evaluated instantiation uses PCA, GMM, and weighted microstyle composition; the reported findings should not be extrapolated to alternative representation choices without further testing.

\section{Results}
\label{sec:results}

For example, guard-clause preference and helper-oriented decomposition are local microstyle indicators; operational styles summarize recurring combinations of such indicators, rather than identifying an individual developer. We evaluate whether OPSR produces recurring, geometrically
organized, interpretable, and operationally useful representations
of programming behavior.

\subsection{Recurring Microstyles and Latent Organization}
\label{subsec:results_microstyles}

\noindent\textbf{RQ1--RQ2.} 
The 105 validated behavioral descriptors were organized into 53 recurring
programming microstyles, including patterns related to guard
clauses, structural depth, function arguments, loop organization,
length checks, and naming conventions.

PCA retained 31 components explaining 80.7\% of the variance.
GMM identified two broad latent regions containing 2,791 and 409
implementations, with a silhouette score of 0.440. These results
indicate measurable global organization while preserving substantial
within-region behavioral diversity.

\begin{figure}[t]
    \centering
    \includegraphics[
        width=0.82\columnwidth,
        keepaspectratio
    ]{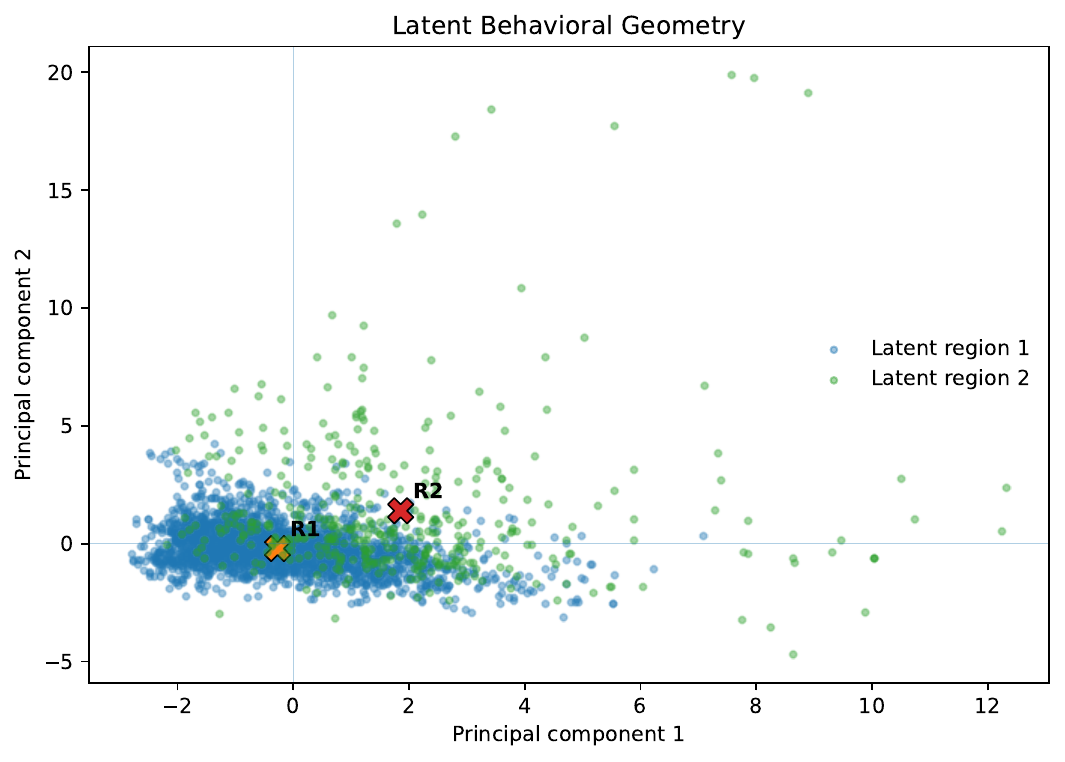}
    \caption{Latent geometry of 3,200 implementations. Colors denote
    GMM regions and crosses their centroids.}
    \label{fig:latent_behavioral_geometry}
    
\end{figure}

Figure~\ref{fig:latent_behavioral_geometry} supports a continuous
interpretation of programming behavior: implementations occupy
structured but overlapping behavioral regions rather than sharply
separated global categories.

\subsection{Operational Programming Styles}
\label{subsec:results_operational_styles}

\noindent\textbf{RQ3.} 
Weighted composition of latent-region membership and microstyle
activation produced 14 operational programming styles spanning
three higher-level orientations: \textit{Structured},
\textit{Library-Oriented}, and \textit{Iterative}. Style frequencies
range from 122 to 574 implementations, with the largest accounting
for 17.9\% of the corpus.

\begin{table*}[!t]
\centering
\caption{Operational programming styles discovered from the APPS corpus. Top microstyles are ranked by their style-composition scores.}
\label{tab:operational_styles}
\small
\setlength{\tabcolsep}{3.2pt}
\begin{tabular}{lrlp{2.8cm}p{3.8cm}}
\toprule
\textbf{Style} & \textbf{Freq.} & \textbf{Macro} & \textbf{Meso characteristics} & \textbf{Top microstyles} \\
\midrule
S0 & 235 & Library-Oriented & Optimization, Complex & M28 (0.68), M43 (0.33), M33 (0.21) \\
S1 & 122 & Library-Oriented & Optimization, Compact, Complex & M17 (3.92), M48 (1.08), M22 (0.91) \\
S2 & 153 & Iterative & Optimization, Compact & M31 (2.89), M30 (2.32), M34 (0.59) \\
S3 & 132 & Library-Oriented & Helper, Optimization, Validation & M26 (3.43), M42 (0.81), M45 (0.41) \\
S4 & 225 & Library-Oriented & Validation, Complex, Optimization & M38 (1.42), M29 (1.06), M48 (0.94) \\
S5 & 170 & Structured & Compact, Validation, Complex & M37 (2.19), M25 (1.62), M20 (0.73) \\
S6 & 222 & Library-Oriented & Validation, Complex, Optimization & M7 (1.81), M44 (1.03), M33 (0.60) \\
S7 & 257 & Library-Oriented & Validation, Optimization, Compact & M32 (0.53), M44 (0.31), M25 (0.24) \\
S8 & 574 & Structured & Compact, Helper, Validation & M36 (0.89), M34 (0.60), M42 (0.58) \\
S9 & 263 & Structured & Validation, Helper, Optimization & M46 (1.39), M47 (1.29), M44 (0.95) \\
S10 & 167 & Structured & Helper, Compact, Validation & M21 (3.97), M20 (0.85), M37 (0.62) \\
S11 & 199 & Structured & Helper, Compact, Optimization & M27 (0.53), M42 (0.48), M29 (0.44) \\
S12 & 223 & Library-Oriented & Validation, Optimization, Helper & M23 (2.44), M44 (0.73), M25 (0.69) \\
S13 & 258 & Structured & Helper, Validation, Compact & M39 (2.49), M40 (0.86), M35 (0.45) \\
\bottomrule
\end{tabular}
\end{table*}

\begin{figure}[t]
    \centering
    \includegraphics[
        width=0.78\columnwidth,
        keepaspectratio
    ]{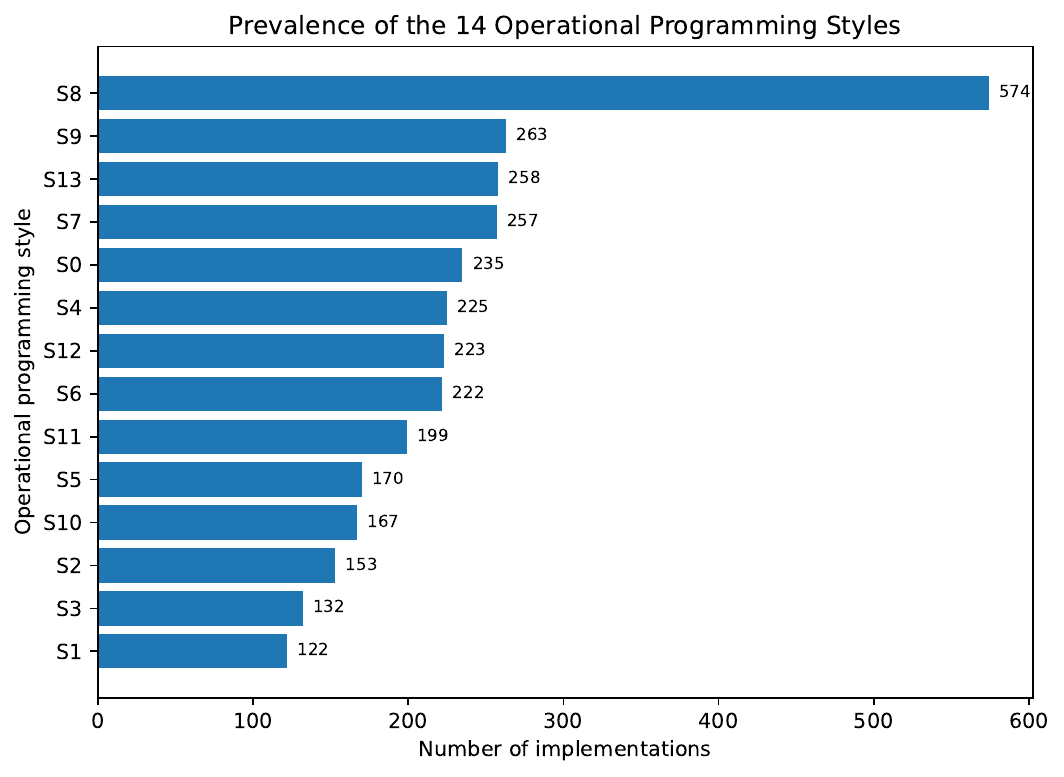}
    \caption{Prevalence of the 14 operational programming styles.}
    \label{fig:operational_style_prevalence}
    
\end{figure}

Table~\ref{tab:operational_styles} reports the complete observed inventory, connecting each style label to its frequency, macro orientation, meso-level characteristics, and leading microstyles. For example, S8 is the most frequent (574 programs) and has a Structured orientation with Compact, Helper, and Validation characteristics; S1 (122 programs) is Library-Oriented, combining Optimization, Compact, and Complex characteristics; and S2 (153 programs) is Iterative, with Optimization and Compact characteristics. These contrasting algorithmically derived profiles illustrate descriptive differences within the learned representation, not human-validated developer categories. The two GMM regions are broader latent components; the 14 styles arise from subsequent weighted composition with microstyle activations, rather than from 14 separate GMM clusters.

\subsection{Prototype Structure and Separability}
\label{subsec:results_prototypes}

\noindent\textbf{RQ4.} 
Operational-style prototypes exhibit distinct microstyle
configurations. Mean pairwise prototype distance was 0.891, ranging
from 0.631 to 1.031, indicating meaningful behavioral differentiation
within the shared latent representation.

\begin{figure}[t]
    \centering
    \includegraphics[
        width=0.98\columnwidth,
        keepaspectratio
    ]{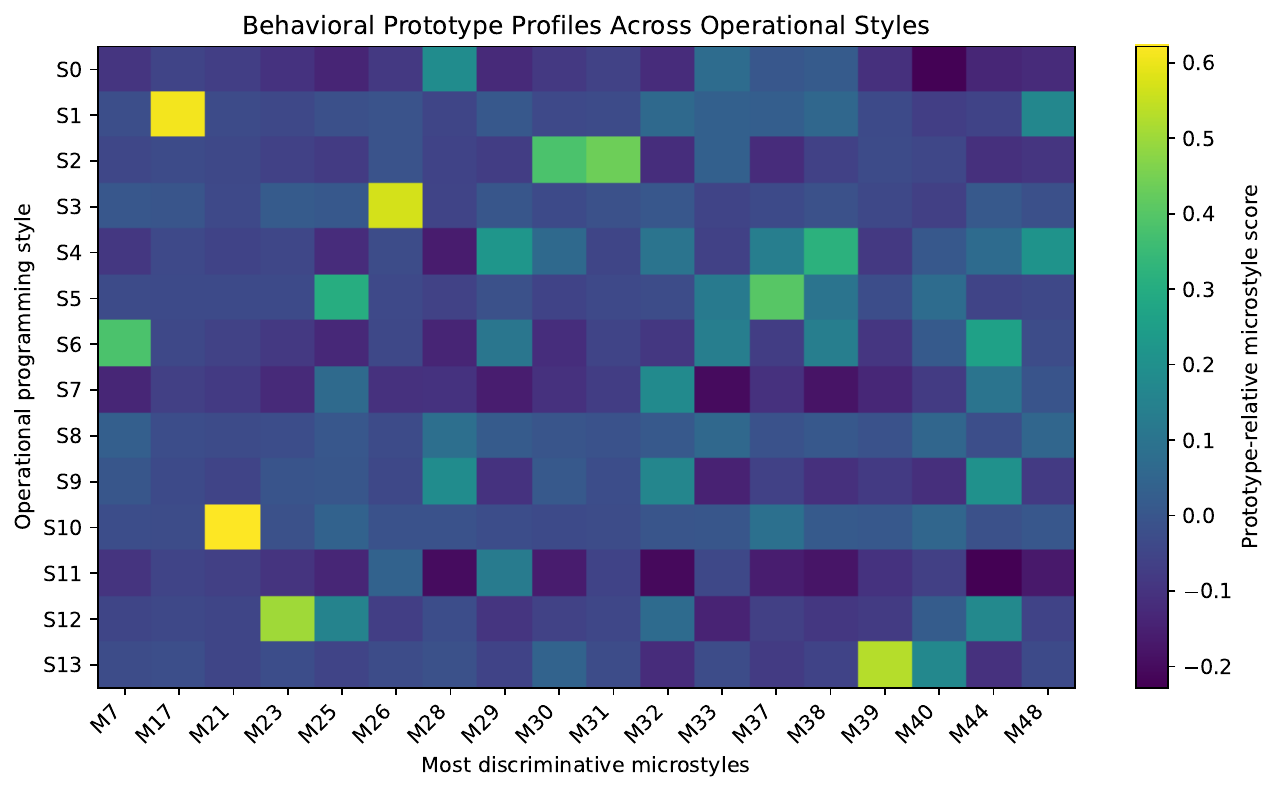}
    \caption{Prototype-relative profiles over the 18 most
    discriminative microstyles.}
    \label{fig:prototype_microstyle_profiles}
    
\end{figure}

Figure~\ref{fig:prototype_microstyle_profiles} shows that styles are
defined by multivariate microstyle profiles rather than individual
features, supporting both interpretability and compositionality. The reported prototype-distance and feature-profile evidence characterizes separation within the adopted representation rather than externally validated semantic categories.

\subsection{Out-of-Sample Representation Quality}
\label{subsec:results_validation}

\noindent\textbf{RQ4--RQ5.} 
Using 2,560 in-sample and 640 out-of-sample implementations,
nearest-representation assignment agreed with reference style labels
in 92.5\% of cases. These labels are derived within the OPSR representation procedure, rather than from independent human annotation. Membership acceptance reached 93.9\%, with
78.1\% satisfying the strong-membership criterion, while mean
neighbor agreement was 0.773.

Mean within-style distance was 0.618, compared with 1.016 between
styles, yielding an inter--intra margin of 0.398. OPSR therefore
supports internal attribution consistency, neighborhood retrieval, and prototype-based comparison for unseen implementations. Neither accuracy against internally produced labels nor membership acceptance establishes independent human agreement about the styles.

\section{Discussion}
\label{sec:discussion}

The empirical results suggest that programming behavior admits a structured operational representation that extends beyond traditional notions of coding style. Rather than being characterized by isolated stylistic attributes, programming implementations exhibit recurring behavioral regularities that can be progressively organized into programming microstyles, latent behavioral regions, operational programming styles, and representative behavioral prototypes.

An important observation is that the learned representation remains continuous while supporting meaningful behavioral abstractions. Although implementations occupy overlapping latent regions, prototype-based operational styles provide stable and interpretable behavioral descriptors suitable for retrieval, attribution, and future personalization. These results support a continuous representation of programming behavior within the evaluated feature space, while retaining discrete operational styles as useful summaries of recurring implementation patterns.

The observed attribution consistency and prototype-level differences provide initial evidence that OPSR can support behavioral comparison and retrieval within the evaluated corpus. Whether these representations improve developer-specific assistance or code generation remains a separate downstream question.

\noindent\textbf{Relationship to concurrent work.} A related manuscript by the same authors, \emph{Can LLMs Really Code Like You? Investigating the Limits of Operational Style Controllability in Code Generation} (WLLFM 2026 submission S22232), uses the operational-style substrate to examine conditioning and generation-time controllability. The present paper instead addresses discovery, composition, prototype structure, and attribution of the representation. The 640 held-out implementations and the 92.5\% assignment-consistency and 93.9\% membership-acceptance results describe the shared OPSR representational assessment, not a second independent validation. The generated-code interventions and style-transfer findings of that related submission are not experiments reported here.\par

The two-region GMM structure and the 14 composed operational styles describe different levels of the same pipeline. Their observed separability, compositional profiles, and assignment agreement support the representational analysis, but cannot independently establish developers' perceived style categories or personalized-generation gains.

\section{Conclusions and Future Work}
\label{sec:conclusion}

This paper introduced the Operational Programming Style Representation (OPSR) framework, a hierarchical behavioral representation framework for modeling programming behavior through programming microstyles, latent behavioral representations, operational programming styles, and behavioral prototypes. The experimental evaluation demonstrates that programming implementations exhibit recurring behavioral regularities that can be organized into interpretable operational representations while preserving compositionality, prototype stability, and out-of-sample attribution.

Beyond the empirical findings, we argue that operational programming styles provide a general behavioral representation layer that may support future personalized software engineering systems. Rather than conditioning software engineering agents on manually specified stylistic attributes, future systems may directly operate over learned behavioral representations that capture how developers construct software.

Future work will investigate larger programming languages, cross-language behavioral representations, repository-level programming styles, temporal evolution of developer behavior, and the integration of operational programming styles into retrieval-augmented generation, personalized code generation, and adaptive software engineering agents.

\section{Limitations}
\label{sec:limitations}

This study focuses on accepted Python implementations from the APPS
benchmark and therefore does not establish generality across
programming languages, repositories, development domains, or
industrial environments. The operational styles are constructed from the same behavioral descriptors subsequently used for internal assessment; thus, these results establish geometric and attribution consistency within the adopted pipeline, not independent human validation of the semantic meaning of each style. The reported out-of-sample attribution likewise tests generalization of internally defined labels, not developer identity or individual preference fidelity. The 14 operational styles are the outcome of the particular feature space and construction settings evaluated here, not an exhaustive taxonomy; alternative datasets, representations, or discovery settings may yield additional or different styles. The 105 features reported here specify the validated descriptors for this OPSR instantiation and should not be silently equated with feature counts reported for other evaluation configurations. Finally, although OPSR supports retrieval, attribution, and
out-of-sample representation, its effectiveness as a conditioning
mechanism for personalized code generation requires direct downstream
evaluation.

\bibliographystyle{IEEEtran}
\bibliography{custom}
\end{document}